# Autonomous lens design for real-world tasks through structured optical reasoning

**Jinxin Liu,[1,2] Yuxuan Gu,[3] Cong Zhou,[4] Haoyang Wu,[5] and He Sun[1,2,*]**

*[1]College of Future Technology, Peking University, Beijing, China*
*[2]National Biomedical Imaging Center, Peking University, Beijing, China*
*[3]School of Software and Microelectronics, Peking University, Beijing, China*
*[4]College of Engineering, Peking University, Beijing, China*
*[5]Department of Precision Instrument, Tsinghua University, Beijing, China*
**hesun@pku.edu.cn*

**Abstract:** Optical lens design underpins cameras, microscopes, and laser systems but still relies on expert decisions throughout optimization. Recent large language model (LLM) agents have begun to automate this process, yet their evaluation largely relies on parameterized tasks that do not fully capture the diversity of real optical prescriptions and physical constraints. Here, we construct a benchmark of 240 optical design tasks from published lens prescriptions and develop OpenLenses, an autonomous optical design agent based on structured optical reasoning. This approach incorporates hierarchical optical expertise into an optimization workflow with six stages. Feedback from ray tracing in Zemax allows the LLM to adapt its design decisions to different optical systems and physical constraints. On 100 general photographic prime lens tasks, OpenLenses increases the design success rate from 57% to 87% compared with an LLM–Zemax baseline. OpenLenses also achieves success rates of 82.5% for telephoto lenses, 80% for wide-field lenses, 55% for zoom lenses, and 50% to 70% for microscope objectives.

## 1. Introduction

Optical lens design is essential to cameras, microscopes, and laser processing systems. Optical engineers select surface geometries, materials, and element spacings to meet requirements for focal length, aperture, field of view, and image quality [1,2]. Although modern optical design software provides accurate ray tracing and numerical optimization, the broader design process still depends heavily on expert judgment [3–5]. Optical engineers must select suitable starting structures, diagnose aberrations, determine optimization variables, construct merit functions, and iteratively refine their designs according to physical feedback. These operations offer substantial opportunities for automation through large language model (LLM) agents capable of coordinating optical design tools and interpreting their outputs [6–8]. However, general purpose LLMs currently lack sufficient specialized optical knowledge and experience in complex optical design. The limited availability of systematic optical design data and expert optimization trajectories further restricts their ability to independently perform such professional engineering tasks.

Recent studies have explored the use of LLM agents for autonomous optical design [9]. For example, LensDesigner integrates optical structure retrieval, physical simulation, controlled structural modifications, numerical optimization, and accumulated design heuristics, demonstrating the potential of LLM agents for autonomous optical design [10]. However, its evaluation primarily relies on 120 parameterized design tasks which may not fully reflect the diversity of optical architectures, design conditions, and physical constraints encountered in practical optical engineering. As a result, the development and evaluation of autonomous design agents remain largely centered on a relatively constrained set of optical design problems, where optimization operations and strategies are tailored to predefined numerical requirements. The ability of such agents to adapt their design decisions and optimization procedures to optical systems with different structural characteristics and physical constraints therefore remains insufficiently explored. In practical optical design, the selection of optimization variables, the ordering of correction procedures, and the interpretation of physical feedback are closely coupled and depend on the optical characteristics of the system. These challenges highlight the need for a representative benchmark grounded in real optical prescriptions, together with a framework for structured optical reasoning that organizes optical expertise and guides adaptive design decisions under diverse physical constraints.

Here, we introduce a dataset of real-world optical design tasks, and develop OpenLenses, an autonomous agent that draws on optical engineering expertise to tackle design challenges within and beyond the dataset (Fig. 1). We first construct a benchmark of 240 optical design tasks from publicly available prescriptions, most of which originate from patents collected in the Lens-designs repository [11]. Through specification extraction, consistency checking, physical ray tracing, and standardized evaluation, we transform these prescriptions into reproducible design problems with traceable optical requirements and reference structures. The benchmark covers general photographic primes, telephoto lenses, wide field lenses, zoom lenses, and microscope objectives at different numerical apertures, incorporating their respective first order specifications, aberration requirements, configuration dependencies, and specimen side optical conditions. Building on these tasks, we develop OpenLenses, an autonomous optical design agent based on structured optical reasoning. We define structured optical reasoning as a design process in which optical expertise guides the selection of design strategies, a staged optimization workflow organizes the sequence of optical corrections, and physical feedback informs subsequent decisions. Optical knowledge is organized into reusable procedures for first-order correction, aberration diagnosis, variable sensitivity analysis, merit function construction, and field balancing, together with specialized strategies for different lens systems. These procedures are incorporated into a six-stage design workflow supported by executable Zemax tools. Within each stage, the LLM autonomously selects optimization variables, adjusts merit function priorities, invokes numerical optimization, and revises its design strategies according to measured optical feedback.

We systematically evaluate our agentic framework on the 240 benchmark tasks with independent physical acceptance criteria. The proposed agent achieves success rates of 87%, 82.5%, and 80% on general photographic primes, telephoto lenses, and wide field lenses, respectively, compared with 57%, 45%, and 42.5% for the LLM–Zemax baseline. It further achieves 70% on low NA objectives, 50% on high NA objectives, and 55% on zoom lenses. Comparative experiments evaluate the effectiveness of the overall structured optical reasoning framework and further examine the contribution of category-specific optical expertise. Through detailed analyses of representative optimization trajectories, we further examine how the agent autonomously identifies optical errors, selects design variables, adjusts aberration correction strategies, and responds to unsuccessful optimization attempts.

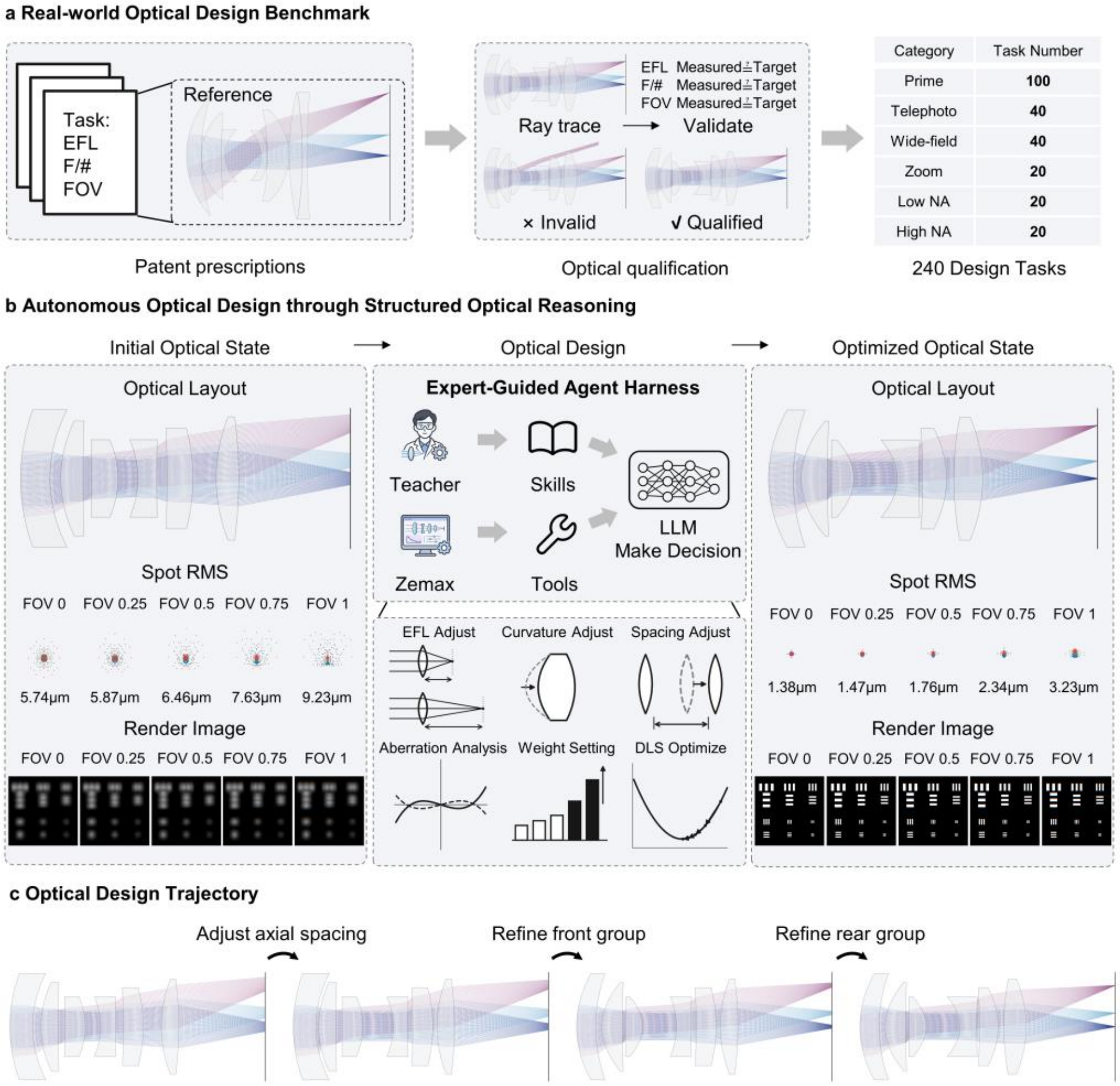

| Category | Task Number |
| --- | --- |
| Prime | **100** |
| Telephoto | **40** |
| Wide-field | **40** |
| Zoom | **20** |
| Low NA | **20** |
| High NA | **20** |

Fig. 1. Overview of the real-world optical design benchmark and structured optical reasoning in OpenLenses. (a) Construction of a real-world optical design benchmark from public patent prescriptions. (b) Structured optical reasoning integrating expert optical Skills, a staged optimization workflow, and physical feedback from Zemax, with representative imaging results before and after optimization. (c) Schematic illustration of progressive optical optimization through spacing and curvature adjustments.

## 2. Methods

### *2.1 Optical prescription processing and benchmark construction*

Optical prescriptions and accompanying technical specifications were collected from Lens-designs [11] and related publicly available optical design resources. The collected records were processed through three steps: specification extraction, optical qualification and standardization, and task construction (Fig. 1a).

First, the effective focal length (EFL), F number, image size, optical configurations, and available structural information were extracted from the original prescriptions and associated records. Second, the reported specifications were cross checked against the optical prescriptions, field definitions were converted into consistent image space quantities, and candidate structures were evaluated through real ray tracing in Zemax. Only prescriptions with consistent optical specifications and valid ray tracing were retained. Third, the qualified prescriptions were organized into design tasks with standardized specifications, defined optical environments, and corresponding reference prescriptions.

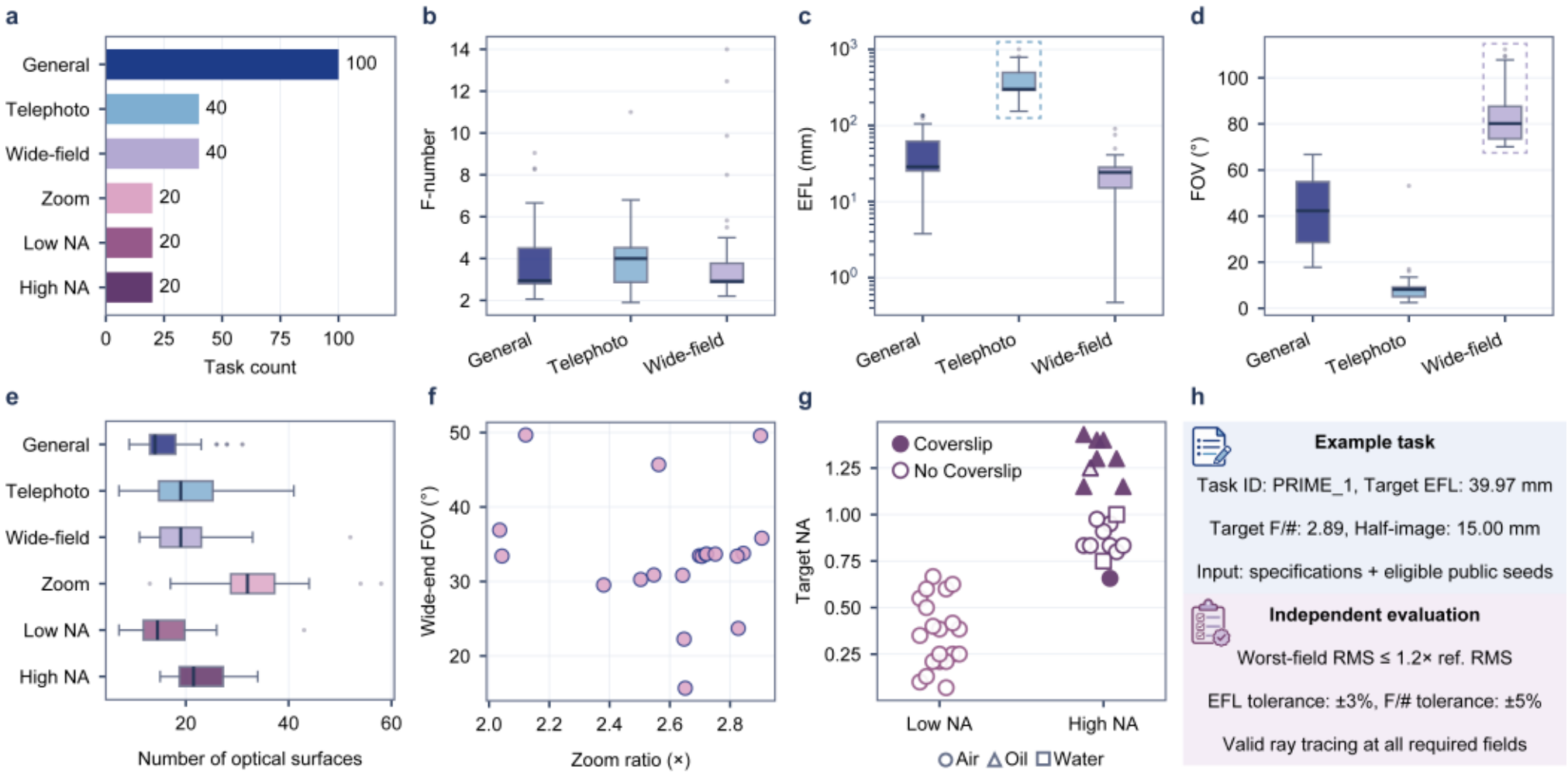

Fig. 2. Composition and optical characteristics of the OpenLenses benchmark. (a) Task counts across six lens categories. (b–d) Distributions of F number, effective focal length (EFL), and diagonal field of view (FOV) for photographic lenses. (e) Number of optical surfaces across all categories. (f) Zoom ratio versus wide end FOV. (g) Target numerical apertures of microscope objectives, distinguished by immersion medium and coverslip condition. (h) Example task specifications and independent acceptance criteria.

Telephoto and wide-field lenses were identified using EFL and estimated diagonal field of view, respectively. Zoom tasks specify multiple focal configurations and configuration dependent group separations [12], whereas microscope objective tasks include NA and specimen side optical conditions, such as immersion media and coverslip specifications [13,14]. Parameters reported in the original records were distinguished from assumptions introduced during optical modeling. Detailed optical specifications and design conditions are illustrated in Fig. S1.

Each benchmark task contains a public design specification and a separately retained reference prescription. The public specification defines the optical requirements presented to the agent, while the reference establishes a physically realizable source design and supplies an image quality target when the optical conditions are matched. Given the importance of suitable starting structures in automated lens design [15], eligible public prescriptions were made available for initialization, with the target reference prescription excluded from the agent's inputs.

## *2.2 Structured optical reasoning in OpenLenses*

OpenLenses implements structured optical reasoning by integrating hierarchical optical knowledge, a six-stage optimization workflow, and physical feedback from Zemax OpticStudio with a pretrained LLM (Fig. 1b). The framework follows established optical design practice, including the selection of suitable starting structures, establishment of first-order optical properties, progressive aberration correction, and refinement of image quality under specified physical constraints. A deterministic controller manages the optimization stages, available tools, and execution safeguards, while the LLM serves as a strategy controller without additional foundation-model training. At each interaction, the LLM receives the task specifications, current optical measurements, available operations, and optimization stage information. Its decisions are translated into executable tool calls, and the resulting physical measurements inform subsequent planning. This architecture combines a common optimization workflow with specialized optical knowledge and adaptive decision-making across heterogeneous lens categories.

**Hierarchical optical expertise.** Optical expertise is encoded in three layers (Fig. S2). General Skills describe reusable principles for first order correction, aberration diagnosis, variable selection, merit function construction, and field balancing. Category specific Skills provide additional guidance for optical power distribution in telephoto lenses, off-axis aberration correction in wide-field lenses, coupled focal configurations in zoom lenses, and specimen side optical conditions in microscope objectives. For selected challenging tasks, particularly high NA objectives and zoom lenses, task specific experience Skills incorporate design priorities identified from previous optimization trajectories, such as persistent EFL mismatch or conflicting configuration dependent objectives.

**Structured six-stage optimization.** Following the optical design principle of establishing first order properties before progressively correcting aberrations and refining image quality, the Agent Harness organizes the design process into six stages: initial assessment, first order correction, coarse aberration optimization, full-field optimization, refinement of available design freedoms, and final validation. The stages are executed sequentially by a deterministic controller, while the LLM selects permitted operations within each stage according to current physical feedback. When necessary, the controller allows bounded returns to earlier stages to correct unresolved optical requirements. The common workflow is extended through category specific operations for telephoto and wide-field prime lenses, multi configuration zoom lenses, and microscope objectives, enabling the same Harness to accommodate different aberration characteristics, coupled optical configurations, and specimen side physical constraints.

**Physical feedback and adaptive decision-making.** Through Python and the ZOS-API, OpenLenses loads optical prescriptions, measures EFL, aperture and RMS spot size, examines aberrations, screens variable sensitivities, selects legal surface parameters, configures merit functions, and invokes Zemax's native damped least squares (DLS) optimizer [16] (Fig. 1b, c). The framework records intermediate measurements, tool calls, and optimized prescriptions. Checkpoints and execution constraints allow the controller to restore the previous design when an operation produces an invalid result or fails to improve the design (Fig. S2). Specialized operations further support configuration dependent group motion in zoom lenses and specimen side optical conditions in microscope objectives. The resulting optical measurements provide feedback for subsequent decisions, including variable reselection, merit function adjustment, optimization stage revisits, and checkpoint recovery.

### *2.3 Experimental evaluation and physical acceptance criteria*

We evaluated OpenLenses under predefined task specifications and execution budgets. We compared OpenLenses with two alternatives. In the first, we removed the Skills for individual lens categories. The second was an LLM–Zemax baseline without the Agent Harness. The LLM–Zemax baseline retained basic optical file operations and numerical optimization tools but did not use the expert Skills or staged execution framework. All settings used the same task definitions, independent evaluation criteria, and underlying LLM, DeepSeek-V4.1-Flash-1017 (API model identifier: deepseek-flash).

All final designs were independently evaluated by reloading the optimized prescriptions into Zemax and tracing rays across the prescribed fields, wavelengths, and configurations. The evaluator measured geometric root mean square (RMS) spot radii and first order specifications, including EFL and aperture, while checking valid ray transmission.

For photographic prime and zoom lenses, we evaluated image quality against the corresponding reference prescriptions. The allowable deviations in EFL and f-number were 3% and 5%, respectively. Zoom lenses also had to satisfy the optical requirements at all three focal settings and meet the prescribed group motion constraints. The detailed acceptance criteria are provided in Section 3.1 of Supplement 1.

For microscope objectives, reference library ray tracing was used to establish separate median image quality thresholds for the low NA and high NA groups. Objective acceptance additionally requires the applicable EFL and NA specifications, together with the prescribed immersion and coverslip conditions. All evaluation thresholds were fixed independently of the LLM's design decisions.

To visualize the imaging performance of representative optical designs, image simulations were performed using geometric point spread functions (PSFs) obtained from Zemax real ray tracing. A resolution target was convolved with the corresponding PSFs at selected field positions for the initial and optimized prescriptions. Further simulation details are provided in Section 3.3 of Supplement 1.

## 3. Results

### *3.1 Optical characteristics of the real-world design benchmark*

The optical prescriptions curated from publicly available patent records and related design resources exhibit substantial variation in optical specifications, structural complexity, and design conditions (Fig. 2). Photographic lenses span a broad range of F numbers, effective focal lengths, and diagonal fields of view (Fig. 2b–d), with telephoto lenses extending to effective focal lengths exceeding 1000 mm and wide-field designs covering diagonal fields of view above 110°. The number of optical surfaces further reflects the variation in structural complexity among the collected prescriptions (Fig. 2e).

Beyond numerical diversity, the collected prescriptions exhibit distinct optical design requirements, as illustrated in Fig. S1. Photographic lenses emphasize first order imaging specifications and field dependent aberrations. Zoom systems require coordinated group motion and simultaneous image quality optimization across multiple focal configurations, with different combinations of zoom ratio and wide end field of view (Fig. 2f). Microscope objectives cover numerical apertures up to 1.43 and operate under different specimen side optical conditions, including immersion media and coverslip specifications (Fig. 2g).

The resulting OpenLenses benchmark comprises 240 optical design tasks, including 100 general photographic primes, 40 telephoto lenses, 40 wide-field lenses, 20 zoom lenses, 20 low NA objectives, and 20 high NA objectives (Fig. 2a). Together with standardized task specifications and independent optical acceptance criteria (Fig. 2h), the collection provides a reproducible basis for evaluating autonomous optical design across a broad range of practical optical requirements.

### *3.2 OpenLenses improves photographic lens design performance*

We first evaluated OpenLenses on general photographic prime, telephoto, and wide-field lenses (Fig. 3). The proposed method achieved success rates of 87%, 82.5%, and 80%, respectively, compared with 57%, 45%, and 42.5% for the LLM–Zemax baseline. For telephoto and wide-field lenses, removing category specific Skills reduced the success rates to 80% and 75%, respectively (Fig. 3a, b).

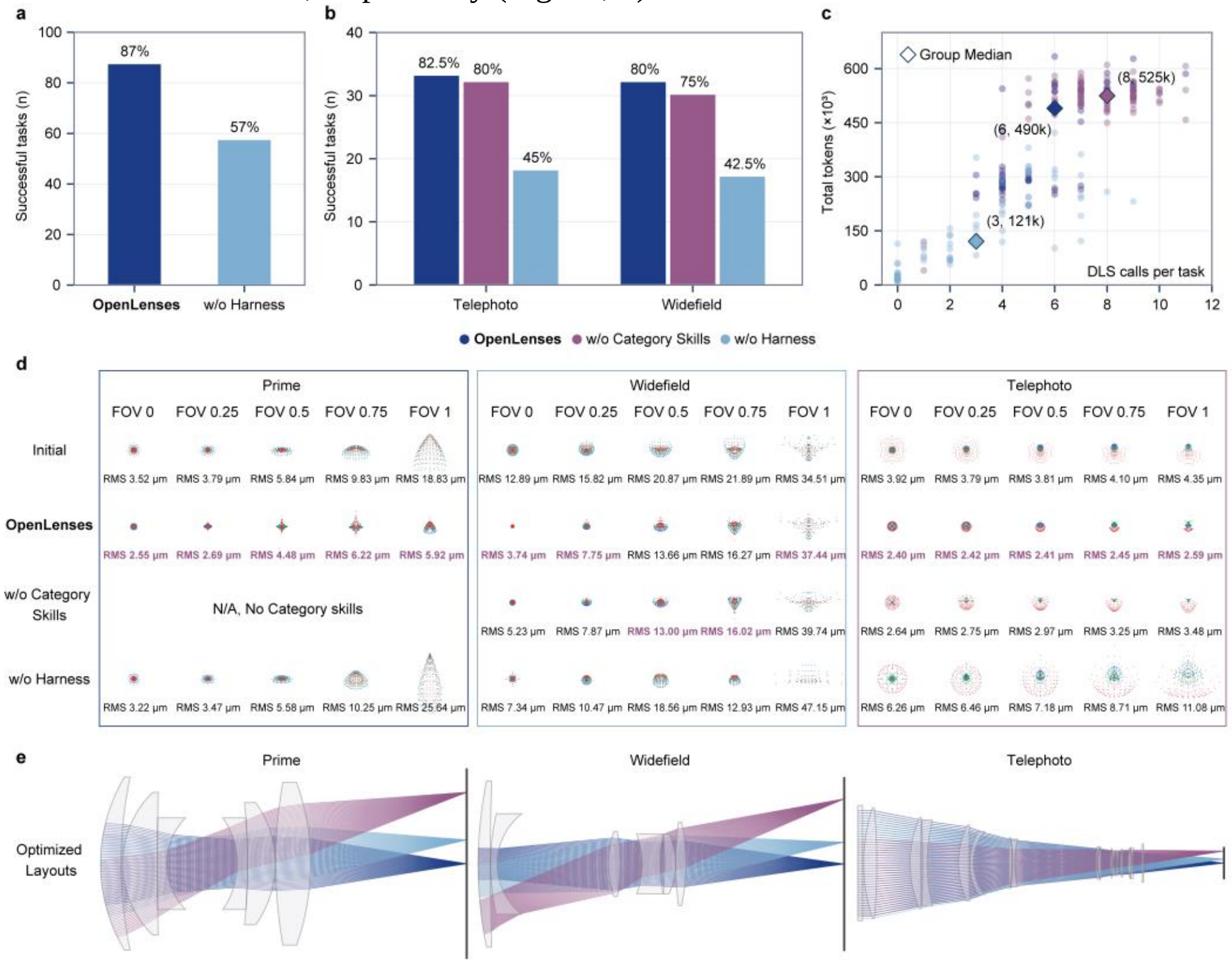

Fig. 3. Performance of OpenLenses on photographic lens design. (a) Numbers and percentages of successful general prime designs obtained using OpenLenses and the LLM–Zemax baseline. (b) Performance comparison on telephoto and wide-field tasks with and without specialized optical guidance or the Agent Harness. (c) Total token consumption versus the number of DLS calls per task; diamonds indicate group medians. (d) Representative spot diagrams and geometric RMS spot radii at five normalized field positions for the initial structures and different optimization approaches. (e) Optimized optical layouts with ray tracing for general prime, wide-field, and telephoto lenses obtained using OpenLenses.

The resource analysis further reveals how expert knowledge shapes the optimization process. The structured Harness provides the LLM with a clear optical design workflow, enabling targeted decisions instead of unguided tool exploration. Category specific Skills further reduce the decision-making cost and numerical optimization effort. Compared with OpenLenses without category specific Skills, the median token consumption decreases from 525K to 490K, while the median number of DLS calls decreases from eight to six in the comparison shown in Fig. 3c. Representative spot diagrams compare the field dependent imaging performance of different optimization approaches (Fig. 3d), with the corresponding optical layouts optimized by OpenLenses shown in Fig. 3e. The detailed optimization process of the general prime example is further illustrated in Fig. S3a–d.

### *3.3 Autonomous design of telephoto and wide-field lenses*

To investigate how structured optical reasoning guides autonomous design decisions, we analyzed two representative optimization trajectories involving telephoto and wide-field lenses with different initial optical conditions (Fig. 4a, b). The key optical design operations are annotated along the trajectories. Figure S4 details the operations prescribed by the controller and those selected by the LLM. The optimization trajectories report the largest RMS spot radius across the evaluated fields. This radius is measured relative to the spot centroid using the RSRE operand in Zemax. The spot diagrams report the polychromatic geometric RMS obtained from independent ray tracing (Fig. 4c, d). Image simulations further illustrate the changes in imaging performance before and after optimization (Fig. 4e, f).

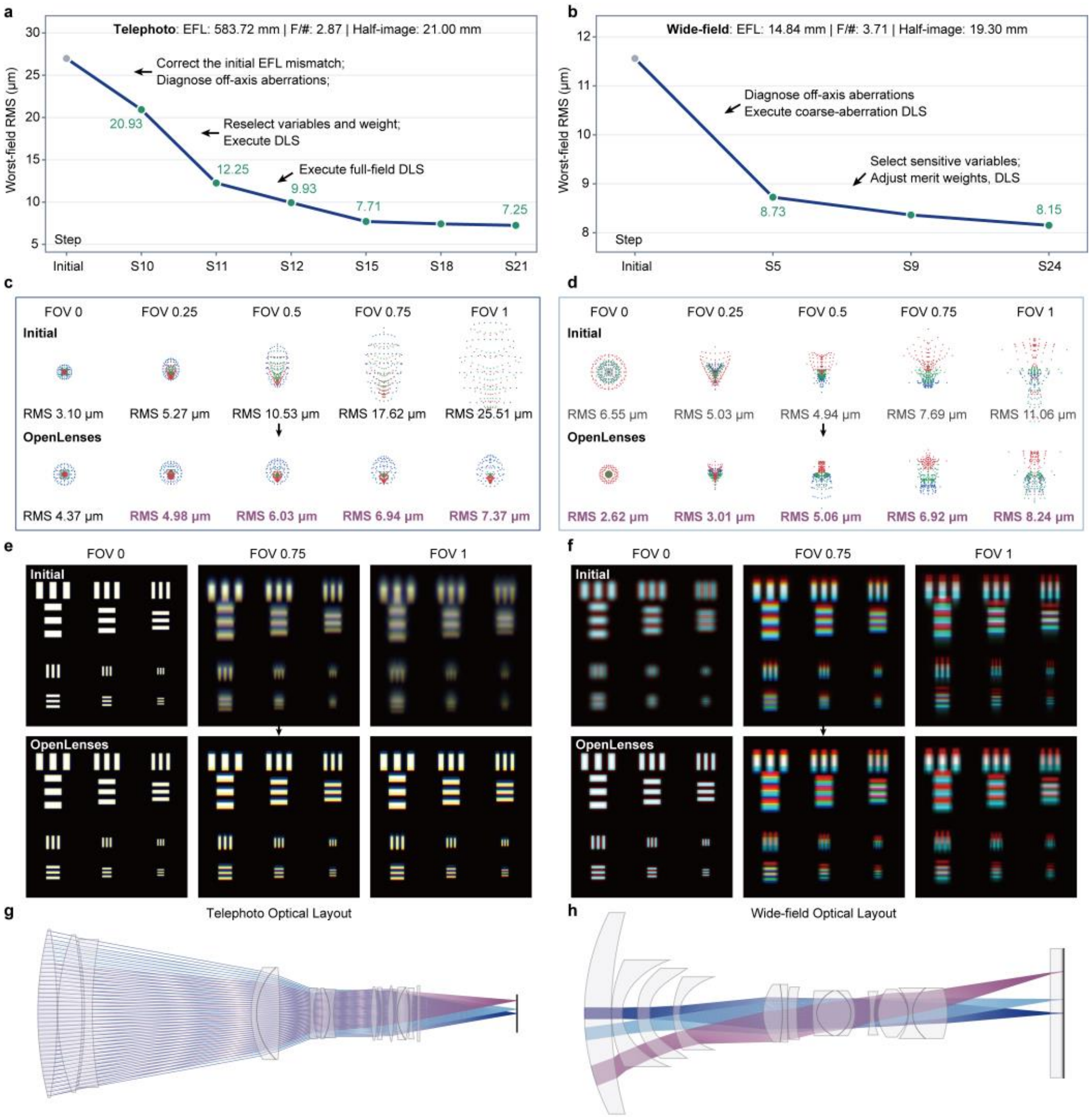

Fig. 4. Autonomous optimization of telephoto and wide-field lenses. (a, b) Worst field RMS optimization trajectories with optical design specifications and key optimization operations for the telephoto and wide-field examples, respectively. (c, d) Spot diagrams and geometric RMS spot radii at five normalized field positions before and after optimization. (e, f) Corresponding simulated images of a resolution target at normalized fields of 0, 0.75, and 1. (g, h) Optimized optical layouts with ray tracing. The optimization trajectories use the Zemax

RSRE operand, whereas the spot diagrams report independently evaluated polychromatic geometric RMS.

In the telephoto example (Fig. 4a), the selected initial structure had an effective focal length of 399.19 mm, substantially deviating from the target of 583.72 mm. After an unsuccessful initial DLS attempt, the LLM autonomously selected an EFL alignment operation to correct this first order mismatch. Subsequent optimization focused on field dependent aberrations. When an early DLS attempt failed to improve the overall design, the LLM reexamined parameter sensitivities, selected a new set of curvature variables, and increased the merit function weighting of peripheral fields. The LLM subsequently initiated two DLS operations that reduced the maximum RMS spot radius from 23.16 to 12.25 μm (Figs. 4a and S4). After the controller performed optimization across all five fields, the LLM further adjusted the optimization variables and merit function priorities. The maximum RMS decreased from an initial value of 26.99 μm to 7.25 μm. The resulting design substantially reduces off-axis aberrations while satisfying the required first order specifications, with geometric RMS spot radii decreasing from 17.62 to 6.94 μm and from 25.51 to 7.37 μm at normalized fields of 0.75 and 1, respectively (Fig. 4c). The simulated images show improved separation and contrast of fine bar patterns at peripheral fields (Fig. 4e). The optimized optical layout is shown in Fig. 4g.

The wide-field example (Fig. 4b) illustrates a different adaptive strategy. With the initial focal length already close to the target, optimization primarily addressed off axis aberrations through curvature, spacing, and aspheric degrees of freedom. The initial DLS attempt increased the worst-field RMS from 11.56 to 24.11 μm, prompting the controller to restore the previous design. After focal length correction, coarse aberration optimization reduced the RMS to 8.73 μm. The LLM then selected sensitive variables and adjusted the merit function weights, further reducing the RMS to 8.36 μm. Subsequent trials with alternative curvature and aspheric variables produced little further improvement. The LLM requested a return to the coarse aberration stage, and the controller approved the request (Fig. S4). Repeating this stage reduced the worst-field RMS from the restored checkpoint value of 8.42 μm to 8.39 μm. Subsequent full-field optimization and refinement reduced it to 8.15 μm. The final design passed independent physical evaluation, with reduced geometric RMS spot radii at the central and peripheral fields (Fig. 4d). The corresponding image simulations illustrate improved bar pattern definition at the central and outermost fields (Fig. 4f), and the optimized optical layout is shown in Fig. 4h. These two examples illustrate how different initial optical conditions lead to different optimization strategies, including first order correction, variable selection according to measured sensitivities, merit function adjustment, and revisiting earlier optimization stages.

### *3.4 Autonomous microscope objective design across numerical apertures*

We next evaluated OpenLenses on microscope objectives spanning low NA and high NA regimes (Fig. 5). OpenLenses achieved 70% success on 20 low-NA tasks and 50% on 20 high-NA tasks. Removing category-specific Skills reduced these rates to 55% and 35%, while the LLM–Zemax baseline achieved 25% and 10%, respectively (Fig. 5a).

For high NA objectives, OpenLenses satisfied the EFL and valid ray criteria in 90% and 95% of tasks, respectively, while the NA and image quality criteria were satisfied in 65% and 60% (Fig. 5b). These results identify simultaneous aperture control and aberration correction as central challenges in high NA design. The field dependent RMS distributions further characterize the influence of expert guidance on image quality across the full field (Fig. 5c).

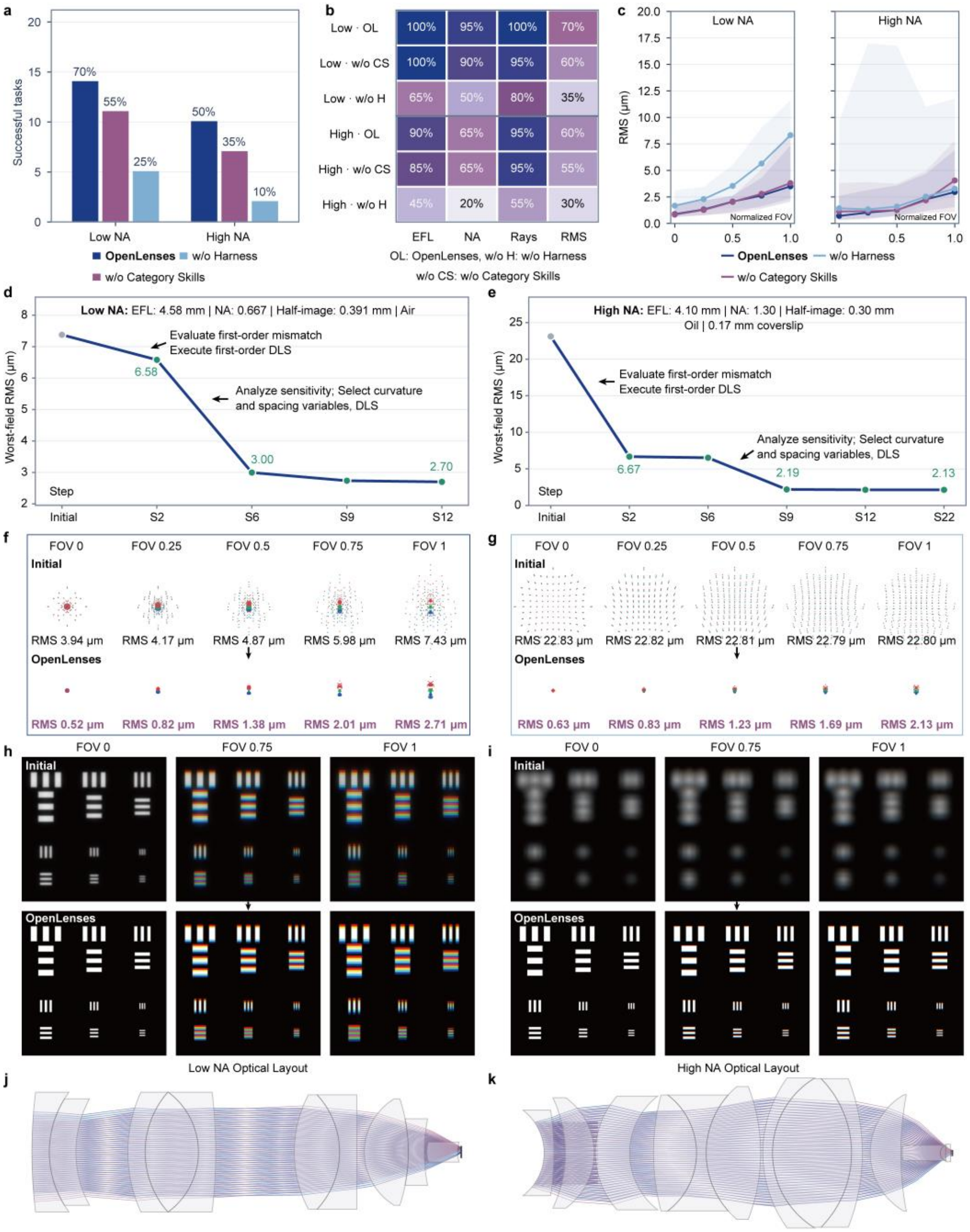

Fig. 5. Autonomous design of microscope objectives across numerical apertures. (a) Numbers and percentages of successful designs for low NA and high NA objectives. (b) Acceptance rates for EFL, NA, ray validity, and RMS criteria. (c) Field dependent median RMS for the three optimization approaches; shaded regions indicate the 25th–75th percentile range. (d, e) Worst field RMS optimization trajectories with optical design specifications and key optimization operations for representative low NA and high NA objectives, respectively. (f, g) Spot diagrams and geometric RMS spot radii at five normalized field positions before and after optimization. (h, i) Corresponding simulated images of a resolution target at normalized fields of 0, 0.75, and 1. (j, k) Optimized optical layouts with ray tracing.

Two representative objective designs further demonstrate the interaction between autonomous decisions and category specific optical constraints (Fig. 5d, e), with their detailed operation traces provided in Fig. S5. For the objective with a target NA of 0.667 in the low NA group, the controller performed an initial DLS optimization that reduced the maximum RMS from 7.38 to 6.58 μm (Fig. 5d). The LLM subsequently analyzed parameter sensitivities, selected curvature and air spacing variables, and adjusted the merit function to emphasize peripheral field performance. The LLM then initiated a DLS optimization that reduced the RMS to 3.00 μm. The LLM then reassessed the residual aberrations, increased the peripheral field weighting, and revised the optimization variables during successive refinements, ultimately reducing the worst field RMS to 2.70 μm. The final design satisfied the prescribed optical requirements and passed independent evaluation. The geometric RMS spot radii decrease across all five fields, with the outermost field RMS reduced from 7.43 to 2.71 μm (Fig. 5f). The corresponding simulated images show improved definition of fine bar patterns across the displayed fields (Fig. 5h), and the optimized optical layout is presented in Fig. 5j.

The high NA example addressed a more demanding optical environment involving oil immersion, a coverslip, and a target NA of 1.30. The controller first performed a DLS optimization, reducing the maximum RMS from 23.11 to 6.67 μm (Fig. 5e). The LLM then selected optimization variables and merit function weights and initiated another DLS optimization. The controller rejected the resulting candidate based on its overall evaluation score, prompting the LLM to revise its variable selection (Fig. S5). Using updated aberration diagnostics and sensitivity measurements, the LLM selected a different combination of curvature and spacing variables and initiated a new DLS optimization, reducing the worst field RMS from 6.52 to 2.19 μm. After optimization across all five fields, the LLM refined the design further, reducing the RMS to 2.13 μm. The final objective achieved an NA of 1.297 and passed independent physical evaluation. The geometric RMS spot radii decrease from an initial range of 22.79–22.83 μm to 0.63–2.13 μm across the five evaluated fields (Fig. 5g). The simulated images exhibit substantial recovery of fine bar patterns at both central and peripheral fields (Fig. 5i). The final optical layout with the prescribed specimen side conditions is shown in Fig. 5k. A further high-NA example is presented in Fig. S3e–h. These examples demonstrate how structured optical reasoning guides aberration correction under different numerical aperture and immersion conditions.

### *3.5 Autonomous zoom lens design across three configurations*

Finally, we investigated autonomous design of zoom lenses requiring coordinated optimization across three focal configurations (Fig. 6a). Among the 20 zoom lens tasks, OpenLenses produced 11 designs satisfying the complete optical criteria in all three configurations, corresponding to a success rate of 55%, compared with eight designs (40%) without category specific Skills and one design (5%) for the LLM–Zemax baseline (Fig. 6a, c).

OpenLenses met the EFL requirement in 80%, 85%, and 80% of tasks at the wide-angle, intermediate, and telephoto settings, respectively (Fig. 6b). Figure 6c further characterizes joint convergence by showing the number of configurations satisfying the complete optical criteria for each task.

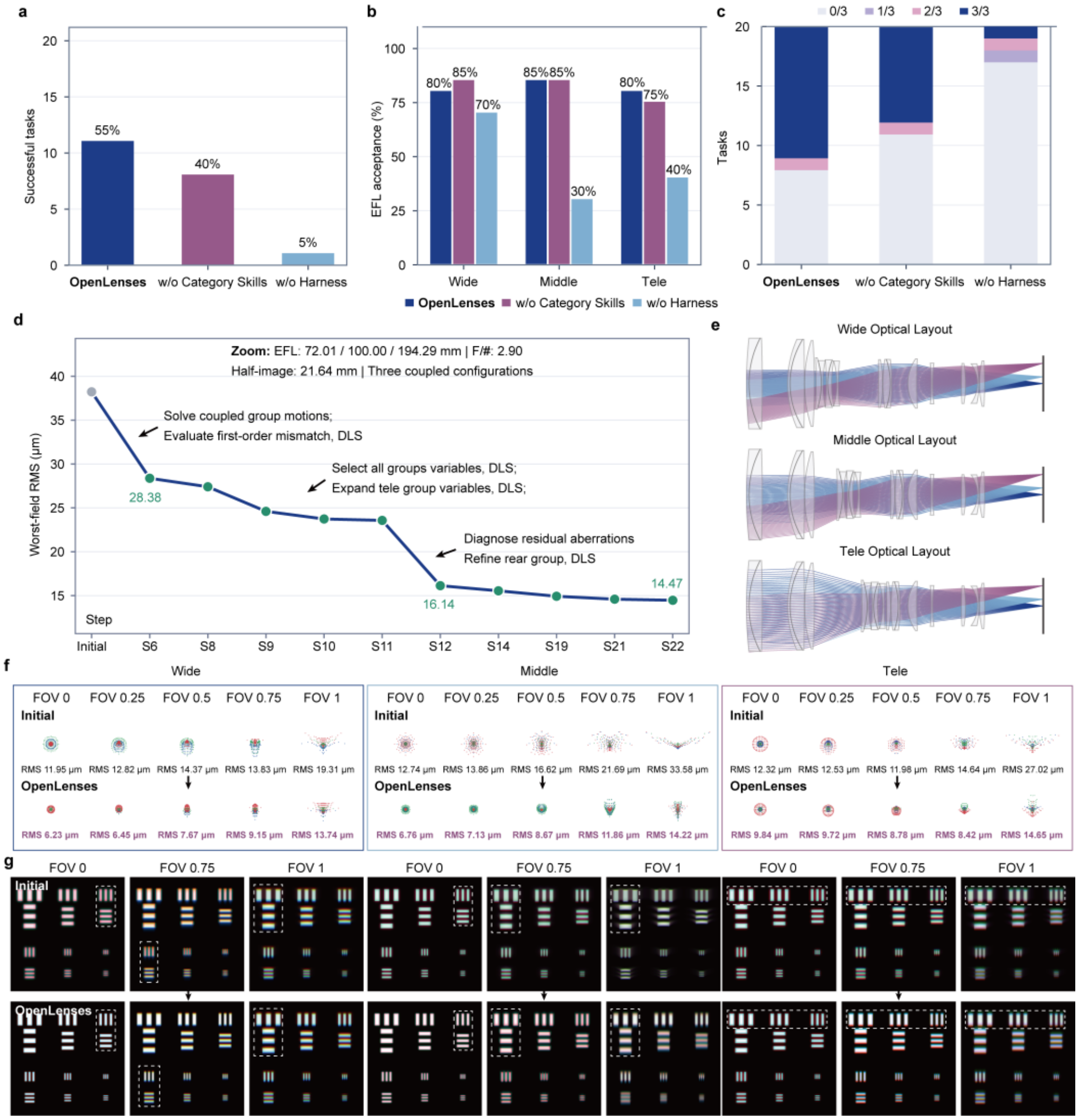

Fig. 6. Autonomous design of three configuration zoom lenses. (a) Numbers and percentages of successful designs across optimization approaches. (b) EFL acceptance rates at the wide angle, intermediate, and telephoto configurations. (c) Distribution of tasks according to the number of configurations satisfying the complete optical acceptance criteria. (d) Worst field RMS optimization trajectory with optical design specifications and key optimization operations. (e) Optimized optical layouts with ray tracing at the three focal configurations and a fixed image plane. (f) Spot diagrams and geometric RMS spot radii at five normalized field positions before and after optimization for all three configurations. (g) Corresponding simulated images of a resolution target at normalized fields of 0, 0.75, and 1. Dashed boxes highlight selected bar patterns for visual comparison.

A representative three configuration zoom lens illustrates autonomous optimization under coupled focal length and image quality constraints (Fig. 6d), with its detailed operation trace provided in Fig. S5. The initial structure exhibited substantial first order and aberration mismatches across the wide angle, intermediate, and telephoto configurations, with a worst field RMS of 38.23 μm. The LLM first autonomously selected configuration dependent group motion corrections to reduce the coupled first order errors, after which the measured worst field RMS decreased to 28.38 μm. The LLM sequentially selected the rear, front, and middle lens groups for targeted DLS optimization, reducing the worst field RMS to 23.57 μm (Fig. 6d and Fig. S5). A particularly effective decision occurred when the LLM expanded the rear group optimization variables and selected a five cycle DLS operation, further reducing the RMS to 16.14 μm. Subsequent refinement and renewed optimization of the middle group reduced the value to 14.47 μm. The final design satisfied the optical criteria in all three independently evaluated configurations, with the corresponding optical layouts shown in Fig. 6e. The geometric RMS spot radii decrease across all five fields in each configuration, with particularly pronounced improvements at peripheral fields (Fig. 6f). The simulated images further illustrate improved separation and definition of fine bar patterns at the three focal configurations (Fig. 6g). This example demonstrates how structured optical reasoning coordinates lens group motion and aberration correction across multiple focal configurations.

## 4. Discussion

In this work, we introduced a benchmark of optical design tasks curated from real-world prescriptions and developed OpenLenses, an autonomous lens design agent based on structured optical reasoning. The benchmark provides traceable design requirements and reference prescriptions for evaluating autonomous optical design under practical optical conditions. By integrating hierarchical optical expertise, a structured optimization workflow, and physical feedback from Zemax, OpenLenses achieved improved design performance over the LLM–Zemax baseline across photographic prime, telephoto, wide-field, zoom, and microscope objective tasks.

The results highlight the importance of structured optical reasoning in autonomous optical design. Establishing first-order optical properties, identifying residual aberrations, selecting effective optimization variables, and adjusting merit function priorities are closely related decisions throughout the design process. The six-stage workflow organizes these decisions according to established optical design principles, while hierarchical optical Skills provide specialized guidance for different optical systems. Physical feedback further enables the LLM to reassess its design decisions, identify ineffective optimization directions, and adapt subsequent operations. The representative optimization trajectories demonstrate how a common design workflow can accommodate different optical conditions through adaptive variable selection, merit function adjustment, and stage revisits. The reductions in median DLS calls and token consumption observed for specialized photographic lenses further illustrate the potential of category-specific expertise to improve computational efficiency.

A promising direction for further development is more effective selection of initial optical structures. The starting prescription strongly influences subsequent optimization, particularly in systems with coupled configurations or demanding aperture and immersion requirements. A structured library of physically compatible designs can support initialization across diverse lens categories. Incorporating optical structure descriptors, calculated aberrations, variable sensitivities, and short optimization probes into the selection process could help identify starting prescriptions with greater optimization potential.

Another direction is to transform accumulated optimization trajectories into reusable optical design experience. OpenLenses records optical states, selected design variables, merit-function settings, tool responses, and checkpoint decisions throughout optimization. Organizing these records into a searchable experience library would allow the agent to retrieve strategies associated with similar optical conditions and refine its decisions through new physical feedback. Such experience could guide subsequent variable selection, merit-function configuration, optimization stage adjustment, and reassessment of starting structures, progressively improving decision quality without additional foundation-model training [17,18]. Further development of these capabilities may extend structured optical reasoning to a broader range of optical systems and increasingly complex engineering requirements.

## Funding

This work was supported by grants from the National Natural Science Foundation of China (32450631, 62371007, 12621002), the National Key Research and Development Program of China (2024YFC3406400, 2022YFC3401100), and the Natural Science Foundation of Beijing Municipality (Z240010).

## Disclosures

The authors declare no conflicts of interest.

## Data Availability

The 240 optical design tasks evaluated in this study and their corresponding reference prescriptions are publicly available at https://github.com/JXLiuPKU/OpenLenses.

## Supplemental document

See Supplement 1 for supporting content.